# FlowBD-R1: Ontology-guided evidence retrieval for redox flow-battery research

**Xiangru Wang[†], Xuan Zhou[†], Runfa Zhao, Chunming Xu, Tianhang Zhou[*]**

China University of Petroleum (Beijing), Beijing 102249, China

[†] Xiangru Wang and Xuan Zhou contributed equally to this work.

[*] Corresponding author. Email: zhouth@cup.edu.cn (Tianhang Zhou).

## Abstract

Redox flow-battery literature spans several chemistries, and results obtained under different processing and operating conditions are not necessarily transferable. We developed FlowBD-R1, a retrieval-augmented generation (RAG) system that combines a source-linked, ontology-guided knowledge graph with hybrid text retrieval and rule-based screening of graph evidence. We tested FlowBD-R1, text-only hybrid RAG and a language model alone on 70 questions used during development and 20 held-out adversarial questions, with two responses per question and setting. Automated rubric-based pass rates were 168/180 (93.3%), 155/180 (86.1%) and 152/180 (84.4%), respectively. On the held-out subset, the two retrieval settings passed 36/40 and 30/40 responses (paired permutation $p=0.125$). Three domain experts rated the 90 first-round FlowBD-R1 answers with reference key points; mean scores for scientific accuracy, completeness and practical utility were 3.89, 4.44 and 3.96 out of 5. All 1,084 response–reference-number pairs resolved to retrieved documents. In an iron–chromium electrode case, researchers selected and tested a literature-informed precursor route at 900–1100 °C. The 1000 °C sample had the highest energy efficiency in the temperature comparison, while efficiency declined in the separate 300-cycle record. The retrieval log allows researchers to inspect evidence and screening decisions before evaluating an answer; the effects of individual system components and of retrieval on experimental decisions remain unmeasured.

## 1 Introduction

Redox flow batteries (RFBs) allow energy capacity and power output to be sized separately. Research on all-vanadium, iron–chromium, zinc-based and organic chemistries has yielded a heterogeneous body of experimental evidence [1, 2]. A material or operating condition reported for one chemistry may be unsuitable for another. Even within a study, heat-treatment temperature describes electrode preparation, whereas operating temperature describes the conditions of cell operation. A useful literature search must recover these distinctions along with the reported measurements.

Retrieval-augmented generation supplies a large language model (LLM) with passages from an external corpus [6, 7]. Similarity-based retrieval can place results from incompatible battery systems in the same answer context. Entity and relation extraction organizes literature into structured records, with its quality depending on terminology and annotations [3–5]. Knowledge graphs represent relations among materials, conditions and measurements [8, 9], while source passages retain qualifications that extraction may omit. Their complementary roles motivate source-linked retrieval that checks graph evidence against the battery system under study [5, 10].

Scientific-agent systems connect language models to chemical tools, experimental operations and materials knowledge [11–14]. Research assistants and hypothesis-generation systems extend tool use to planning and evaluating research candidates [18–22]; their evaluation and reliability remain active research questions [15–17]. In flow-battery research, Chat-RFB combines a knowledge graph with an LLM for question answering [23]. A remaining question is how to combine source passages with graph facts, screen those facts against battery-system context and retain the evidence used to construct an answer.

FlowBD-R1 combines a domain schema for battery entities and relations [8, 24–26] with parallel graph and hybrid text retrieval. The system screens graph evidence and records queries, filtering decisions, fallback events and source links [27–29]. We compare the complete pipeline with text-only hybrid RAG and an LLM-only setting, separating questions used during development from a held-out adversarial set. A separate iron–chromium electrode case illustrates how researchers used the retrieved literature to select and test a preparation route.

## 2 Results and discussion

### 2.1 FlowBD-R1 architecture and task-solving workflow

FlowBD-R1 separates offline literature processing from online retrieval and generation (Fig. 1a,b). The graph links relation and measurement facts to supporting chunks and domain entities. At query time, the system extracts entities, technical intent and battery context, then queries Neo4j and Milvus in parallel. Ontology-constrained path pruning (OCPP) screens the retrieved graph evidence and can restore an earlier evidence set through a fallback. The text channel uses dense and sparse retrieval, rank fusion and reranking, with a document-level battery-system filter when triggered. Fixed context-assembly rules combine the resulting graph evidence and text passages before generation. The retrieval log preserves executed queries, screening decisions and source links; the answer's numbered literature citations refer to the retrieved text sources.

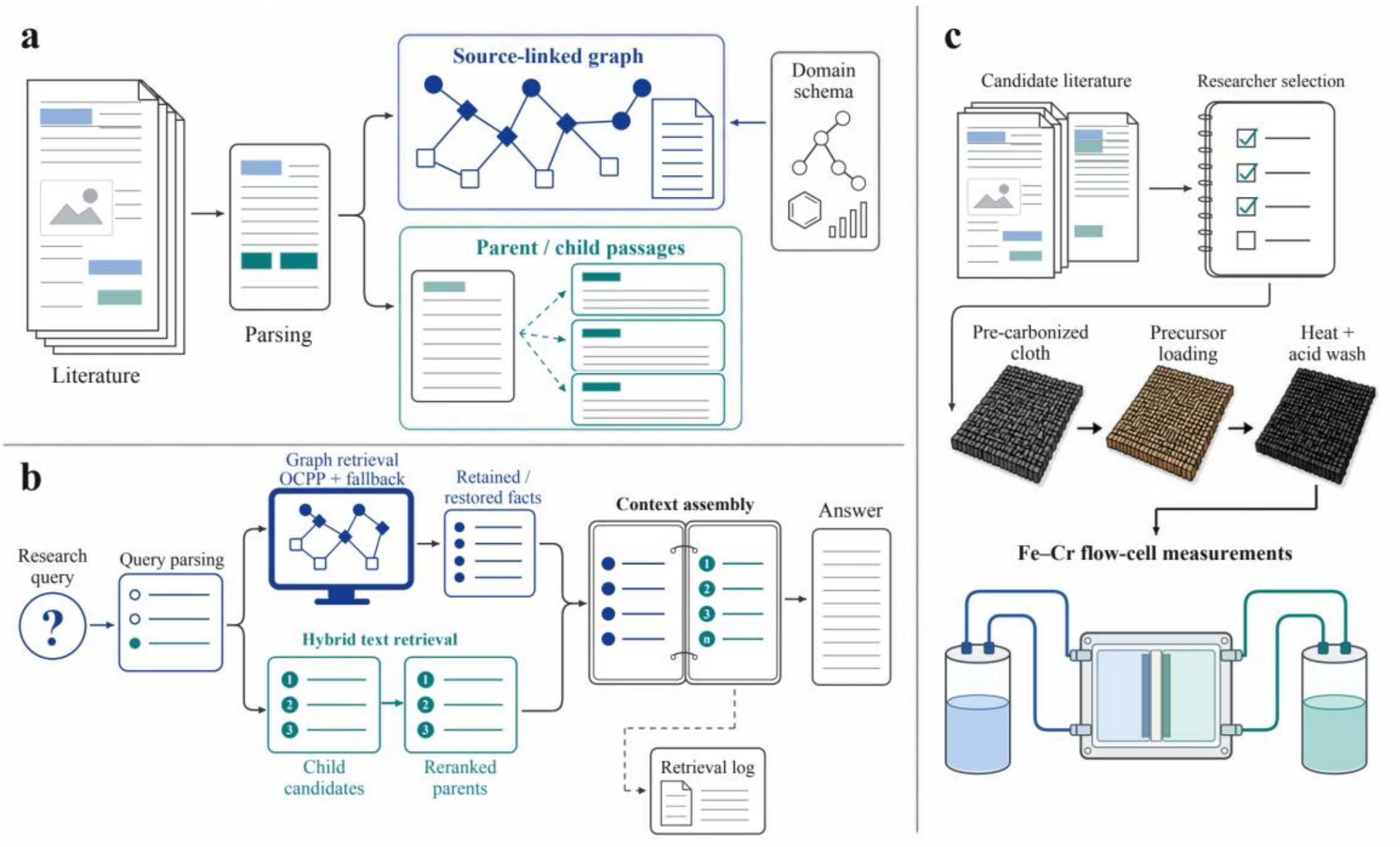

**Fig. 1.** Overview of FlowBD-R1. a, Literature processing into a source-linked knowledge graph and hierarchical text index; the domain schema guides graph construction. b, Parallel graph and text retrieval. Only retrieved graph evidence undergoes OCPP; graph facts and reranked text passages enter context assembly before generation. The retrieval log preserves queries, screening decisions and source links. c, Researcher-led selection of a candidate electrode preparation route, material processing and iron–chromium flow-cell measurements. Documents, graphs and laboratory objects are schematic.

### 2.1.1 Multisource corpus construction and document preprocessing

The text index contains 510 source parsing units from RFB-related journal articles and preprints published between 2000 and 2025. MinerU processing produced 83,622 records: 16,894 parent chunks and 66,728 child chunks, each retaining source identifiers and local context. The parsing-unit count differs from the number of unique publications. Every text-index identifier maps to a graph document, while the graph contains two additional documents. Section 5.2 describes the document correspondence, duplicate content and screening procedure.

### 2.1.2 Ontology-guided knowledge construction and hybrid retrieval

The domain schema defines entity classes, semantic relations and domain/range constraints (Fig. 2a) [24, 26, 30]. The evaluated Neo4j graph contained 210,300 nodes and 341,458 relationships: 512 document nodes, 33,153 chunks, 109,433 entities, 67,201 facts and one generation marker. Facts link to supporting chunks. Measurement facts store a metric and reported value, while facts relating two entities link to subject and object. These counts describe the stored graph; schema consistency and extraction accuracy require separate evaluation [25, 31, 32].

Neo4j retrieves facts with supporting documents, and Milvus retrieves and reranks text passages (Fig. 2b) [6, 9, 33–36, 48]. OCPP screens graph evidence using domain terms, battery-system vocabularies and numerical rules (Fig. 2c). Systems explicitly compared in the question remain in scope, and system-neutral material knowledge can pass. A processing method may therefore remain relevant across chemistries even when an electrolyte composition or operating window does not. If screening leaves fewer than ten relations, fallback restores the preceding or original set and can reintroduce excluded evidence. The log records both removals and restorations; the rule definitions and trigger counts are given in Methods.

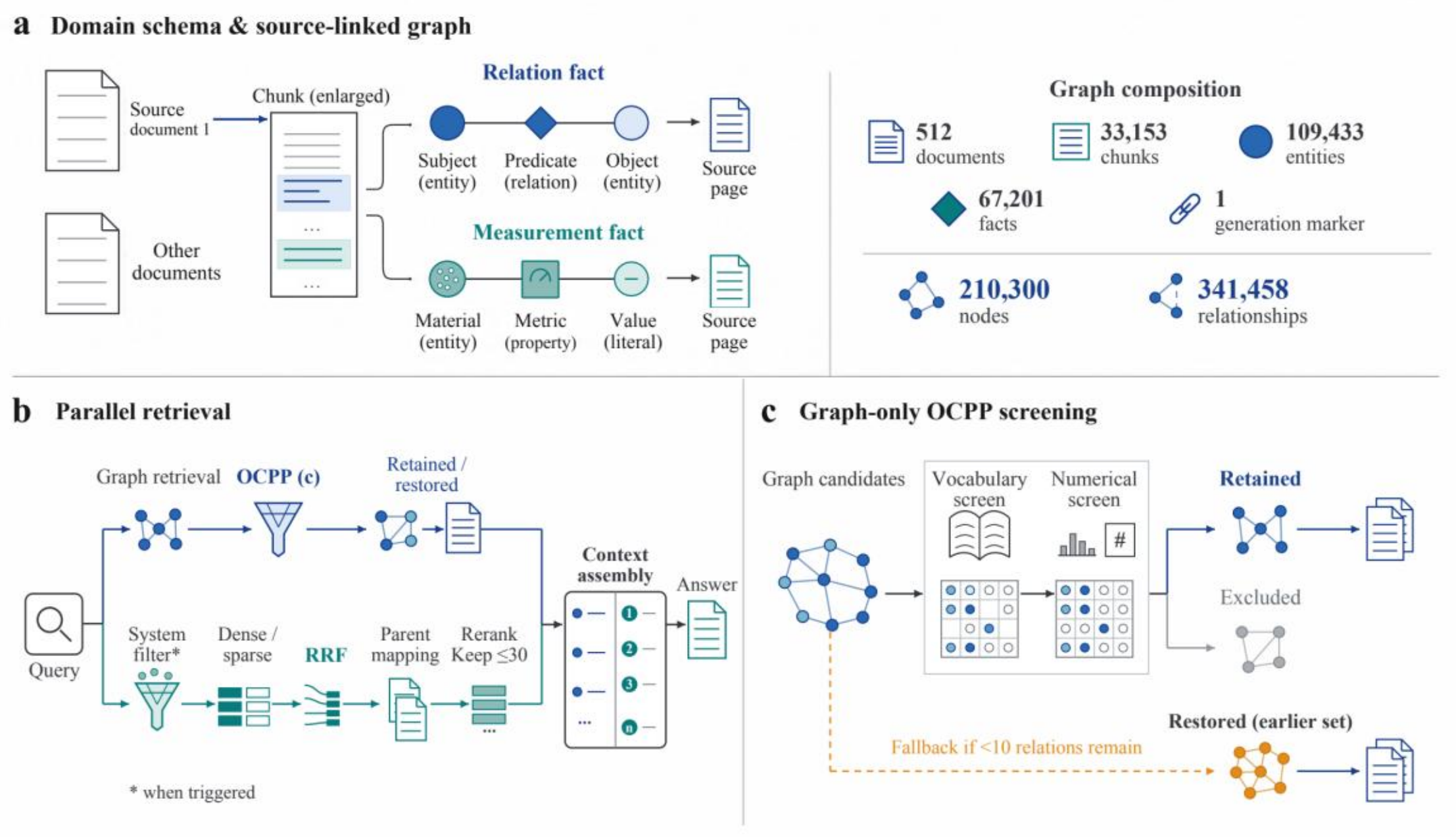

**Fig. 2.** Source-linked knowledge representation and hybrid retrieval. a, Conceptual relation and measurement facts with source provenance and counts from the evaluated graph. b, Parallel graph and text retrieval. When triggered, a document-level battery-system filter restricts text retrieval. Reciprocal rank fusion combines dense and sparse rankings, and child chunks are mapped to parent passages before cross-encoder reranking and retention of up to 30 passages. Graph background and numbered text passages remain distinct during context assembly. c, Graph-only OCPP screening using domain and battery-system vocabularies and numerical rules. When fewer than ten relations remain, fallback can restore a preceding or original set, including previously excluded evidence. The graph glyphs illustrate evidence records rather than the exact database-edge topology.

## 2.2 Answer performance and retrieval provenance

We assessed retrieval provenance and answer performance separately [27–29]. The provenance check examined whether reference numbers resolved to retrieved documents; the benchmark evaluated responses against task-specific rubrics.

### 2.2.1 Retrieval provenance and reference traceability

Each retrieval log stores the extracted entities, inferred intent, activated tools, executed Cypher statements and retrieved graph evidence. OCPP records battery-system assignments, relation counts, applied rules, removals and fallback events. All 180 retained FlowBD-R1 responses included a literature-source list, and each of the 1,084 distinct response–reference-number pairs resolved to a retrieved document. The check verifies the reference mapping; support for individual scientific claims was not assessed.

### 2.2.2 Benchmark performance and baseline comparison

The original 70 questions comprised 45 factual questions, 10 adversarial questions with flawed premises or incompatible battery contexts, and 15 multi-hop or cross-domain questions. They were used during development. A further 20 adversarial questions were frozen after the system configuration was fixed. FlowBD-R1, text-only hybrid RAG and the LLM alone each answered all 90 questions twice (Fig. 3a–c). The text-only baseline used the same text index, dense and sparse retrieval, rank fusion, reranking and document-level system filtering as the full system, without graph evidence or OCPP. The LLM-only setting used no external retrieval. Generation prompts and budgets differed between settings (Section 5.1).

Automated rubric-based scoring gave FlowBD-R1 168/180 passes (93.3%), text-only hybrid RAG 155/180 (86.1%) and LLM-only 152/180 (84.4%). Averaging the two rounds within each question, FlowBD-R1 exceeded text-only hybrid RAG by 7.2 percentage points on the combined set (paired bootstrap 95% CI 1.7 to 13.9; exact paired permutation $p=0.033$). On the original set, the retrieval settings passed 132/140 and 125/140 responses, respectively, with the largest difference on the ten original adversarial questions (18/20 versus 13/20). On the held-out set, they passed 36/40 and 30/40 responses. FlowBD-R1 scored higher on four held-out questions and tied on sixteen; the held-out comparison alone did not establish a difference between the retrieval settings (exact paired permutation $p=0.125$).

Across the 180 retained FlowBD-R1 runs, median end-to-end time was 221 s, mean time was 229 s and the 90th percentile was 325 s. The measurements include a parallel auxiliary LLM analysis displayed in the interface, exclude discarded attempts, and describe the deployment with local retrieval and a commercial model endpoint. OCPP was not timed separately.

### 2.2.3 Reference-free quality ratings by model judges

In a separate assessment, four model judges each rated the same 90 first-round FlowBD-R1 answers without a reference answer, yielding 360 valid evaluations (Fig. 3d). On a five-point scale, mean scientific accuracy ranged from 3.20 to 4.36 across judges, completeness from 4.26 to 4.82, and practical utility from 3.84 to 4.67. Scientific accuracy had the lowest mean for every judge. These ratings characterize FlowBD-R1 answers only; the baselines were not rated in this assessment. Model judgments can also reflect verbosity, position and self-enhancement biases [47].

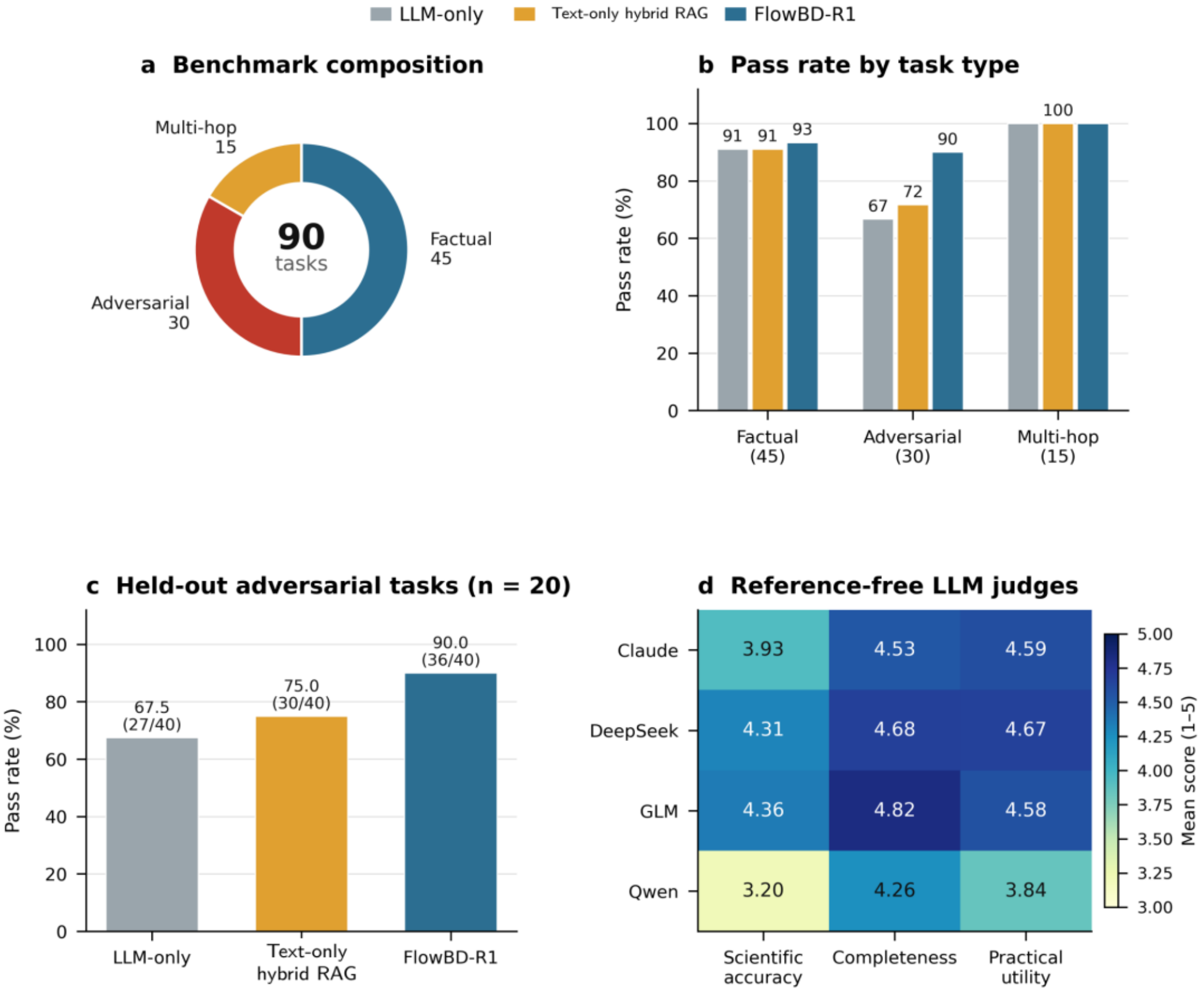

**Fig. 3.** Benchmark composition and response evaluation. a, Composition of the 90-question set: 70 original questions used during development and 20 held-out adversarial questions. b, Rubric-based pass rates by task type, with two responses per question and setting. Text-only hybrid RAG combines dense and sparse text retrieval, rank fusion and reranking. c, Pass rates on the held-out subset also included in b (20 questions and 40 responses per setting). d, Mean reference-free quality ratings of the 90 first-round FlowBD-R1 answers by four model judges. Each cell averages 90 ratings on a five-point scale.

#### 2.2.4 Expert ratings of first-round responses

Three domain experts who had not participated in development rated all 90 first-round FlowBD-R1 responses with reference key points (Table 1). For scientific accuracy, completeness and practical utility, the mean scores were $3.89 \pm 0.57$, $4.44 \pm 0.52$ and $3.96 \pm 0.54$, respectively (mean ± SD across 90 response-level means after averaging the three raters). Absolute-agreement, average-measure ICCs were 0.689, 0.662 and 0.550, respectively. On the 30 adversarial questions, majority judgments classified 28 responses as recognizing the flawed premise and two as partially recognizing it. None was classified as unrecognized. The experts assessed the first-round full-system answers only.

**Table 1.** Expert ratings of the 90 first-round FlowBD-R1 responses. Each of three reviewers rated every response on a five-point scale with access to reference key points. SD is calculated across the 90 response-level means, after averaging the three reviewers within each response. ICC(A,3) denotes absolute agreement for the mean of three raters.

| Dimension | Mean ± SD | ICC(A,3) |
| --- | --- | --- |
| Scientific accuracy | 3.89 ± 0.57 | 0.689 |
| Completeness | 4.44 ± 0.52 | 0.662 |
| Practical utility | 3.96 ± 0.54 | 0.550 |

## 2.3 Expert-led electrode case study in iron–chromium flow batteries

The electrode case examined whether precursor-assisted treatment at 900–1100 °C could produce ordered carbon domains in a functional iron–chromium flow-battery electrode. FlowBD-R1 organized candidate literature; researchers chose the route, screened formulations, prepared the electrodes and performed the measurements (Fig. 1c). The effect of the retrieved literature on their choice of route was not measured.

### 2.3.1 Candidate selection, preparation workflow and precursor screening

Literature on transition-metal-assisted carbon restructuring and nitrogen-containing precursors informed the candidate routes [37–42]. It supplies synthesis background across electrochemical systems, without validating Fe/Cr kinetics in the present electrode. Researchers chose 3-aminophenol, $FeCl_3 \cdot 6H_2O$ and hexamethylenetetramine (HMT), screened molar ratios of 1:0.7:0.6, 1:1:0.7 and 1:2:1 in that order, and selected 1:1:0.7 for temperature screening. Figure 4a,b shows the candidate assessment and preparation sequence: precursor synthesis, loading onto PAN cloth pre-carbonized at 800 °C, treatment under $N_2$, and hydrochloric-acid washing. Carbon K-edge XANES compares P-CC, commercial T-CC and Fe/N-CC (Fig. 4c). TEM and N 1s XPS were used to characterize the pyrolysed 1:1:0.7 precursor (Fig. 4d,e). Supplementary Fig. S3 shows TEM images for the two other formulations and the nitrogen adsorption–desorption isotherm. Fe 2p spectra labelled by treatment temperature are provided in Supplementary Fig. S8. N 1s and Fe 2p peak positions alone leave the $Fe–N_x$ coordination geometry unresolved.

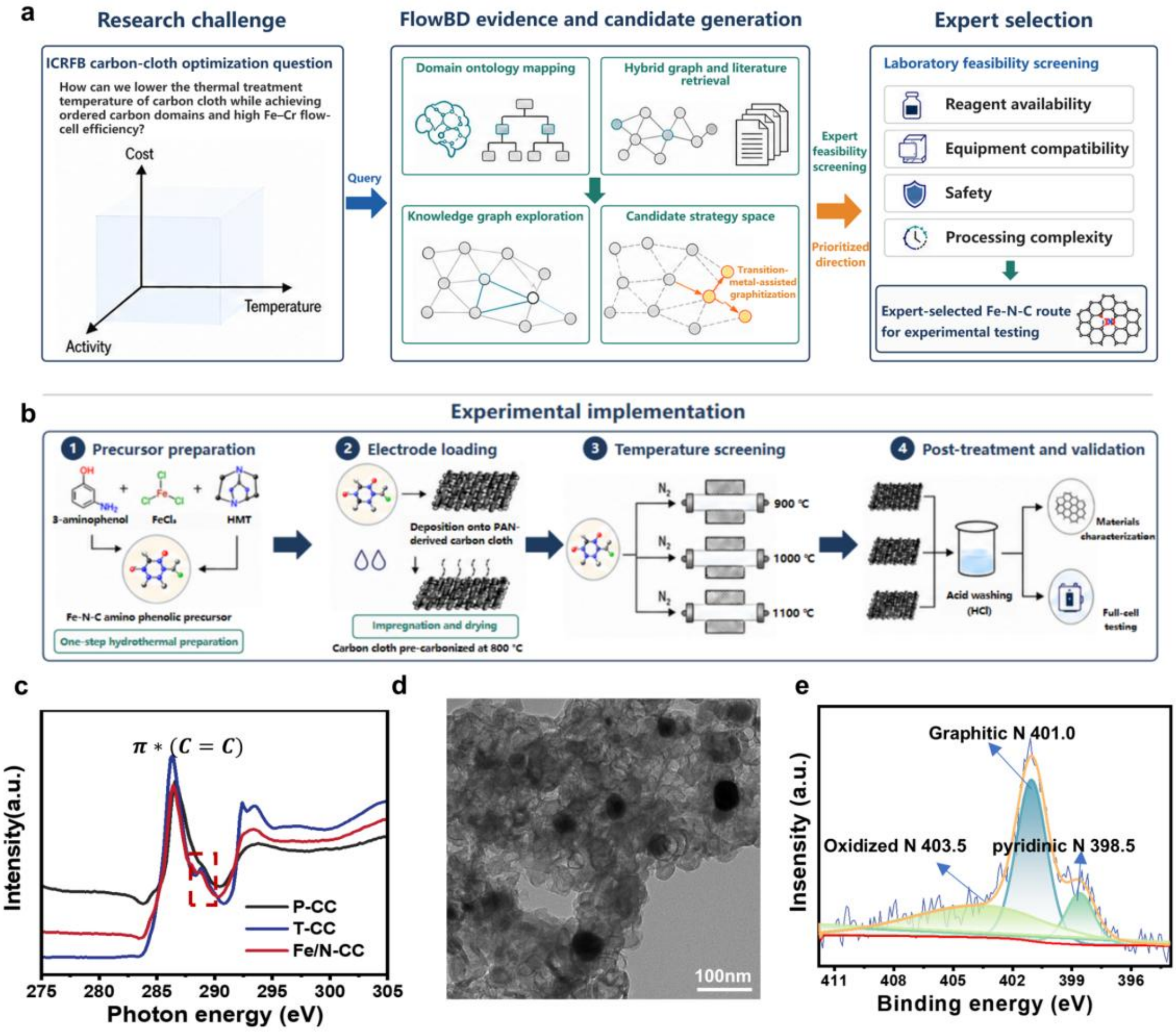

**Fig. 4.** Candidate routes and electrode preparation. a, Candidate evidence and researcher selection. b, Precursor preparation, impregnation onto PAN cloth pre-carbonized at 800 °C, treatment at 900, 1000 and 1100 °C under $N_2$, and HCl washing. c, Carbon K-edge XANES spectra of P-CC, T-CC and Fe/N-CC. d, TEM of the pyrolysed 1:1:0.7 precursor. e, N 1s XPS of the same precursor. The chemical-network cartoons are schematic and do not establish a coordination geometry.

### 2.3.2 Carbon ordering after thermal treatment and acid washing

After acid washing, HRTEM shows parallel ordered fringes in the treated material (Fig. 5a). Before washing, local spacings near 0.34, 0.20 and 0.24 nm are visible (Supplementary Fig. S1). The 0.24-nm feature remains unassigned, and 0.20 nm alone cannot distinguish metallic Fe from nearby carbide reflections. These local images do not resolve the interfacial chemistry or establish a dissolution–precipitation mechanism. GIWAXS profiles and two-dimensional patterns have a feature near $q \simeq 1.85$ $Å^{-1}$ (Fig. 5b and Supplementary Fig. S2), corresponding to $d=2\pi/q \simeq 0.340$ nm and consistent with graphitic (002)-like ordering. Reported Raman $I_D/I_G$ ratios are 1.19 for P-CC, 1.10 at 900 °C, 0.99 at 1000 °C and 1.11 at 1100 °C (Fig. 5c). The minimum at 1000 °C applies to these samples; its interpretation as order or defect density depends on the disordered-carbon regime and fitting method [45].

The structural measurements describe the composite electrode. They do not distinguish carbon in the precursor-derived coating from the PAN-derived fibres, so ordering of the fibre body remains unresolved. C K-edge XANES adds information on local carbon electronic structure (Fig. 4c) [46]. The molecular-dynamics results provide exploratory structural descriptors (Supplementary Figs. S6,S7). The non-reactive Fe–C interaction leaves carbide chemistry outside the model, and the upper limit of 1200 K does not cover the 1000–1100 °C treatments. The reported descriptors do not independently establish an iron phase-transition mechanism.

### 2.3.3 Interfacial response, temperature comparison and full-cell cycling

Fe-couple peak current density varies approximately linearly with the square root of scan rate, with stronger responses for the treated electrodes than for P-CC (Fig. 5d). The scaling is consistent with a diffusion contribution; quasi-reversibility and an intrinsic heterogeneous rate constant cannot be determined from this comparison. Supplementary Fig. S4 provides the reported impedance data, fit curves and fitted parameters. Among the three treatment temperatures, the 1000 °C electrode has the highest energy efficiency over the 60-cycle comparison (Fig. 5e). Representative voltage–capacity profiles are shown in Supplementary Fig. S5. Among all tested samples, the electrode treated at 1000 °C delivers the highest charge and discharge capacities.

Both Fe/N-CC and commercial T-CC lose energy efficiency as the reported current density increases from 80 to 200 $mA\ cm^{-2}$ (Fig. 5f). Fe/N-CC is higher over several segments, the curves are close in others, and T-CC is higher near the end of the return segment. The return sequence also falls short of complete recovery to the initial efficiency.

In the 300-cycle record for Fe/N-CC-1000, the blue, red and black series are labelled CE, VE and EE, respectively (Fig. 5g). CE remains relatively high while VE and EE decline with cycling. For positive charge/discharge capacities and capacity-weighted mean voltages, the efficiencies are

$$\mathrm{CE} = \frac{Q_{\mathrm{dis}}}{Q_{\mathrm{ch}}}, \quad \mathrm{VE} = \frac{\overline{V}_{\mathrm{dis}}}{\overline{V}_{\mathrm{ch}}}, \quad \mathrm{EE} = \frac{E_{\mathrm{dis}}}{E_{\mathrm{ch}}} = \mathrm{CE}\,\mathrm{VE}. \tag{1}$$

These are dimensionless ratios. In percent, EE(%)=CE(%)VE(%)/100, with all quantities evaluated for the same cycle. The product of separately averaged CE and VE need not equal the average of cycle-wise EE. The observed efficiency decline does not establish capacity retention or a constant degradation rate.

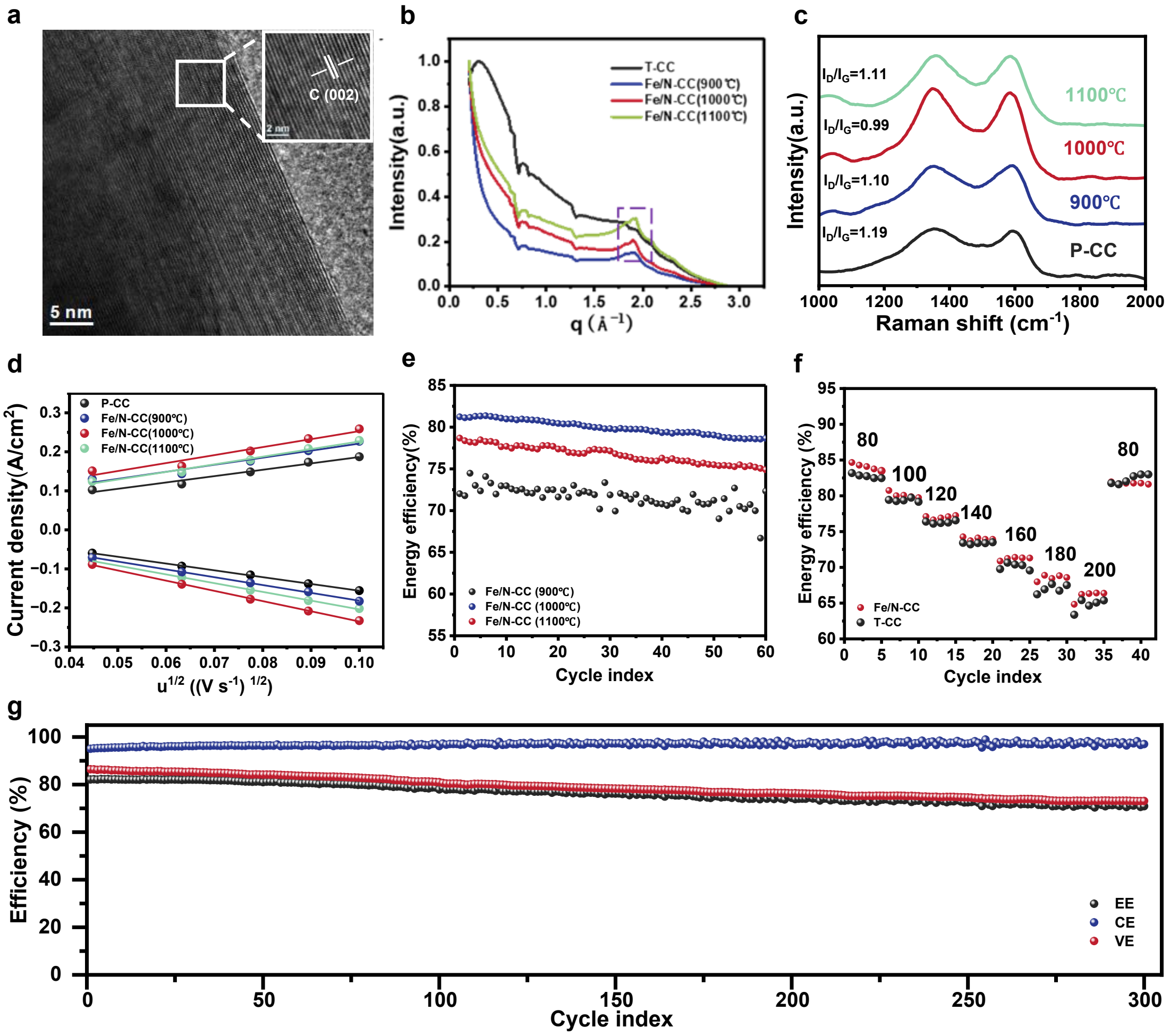

**Fig. 5.** Structural and electrochemical measurements of Fe/N-CC. a, HRTEM and local lattice view after acid washing. b, GIWAXS radial profiles. c, Raman spectra and reported $I_D/I_G$ ratios. d, Fe-couple peak current density versus square root of scan rate. e, Energy efficiency during the 60-cycle temperature comparison. f, Energy efficiency during the rate and return sequence. g, CE (blue), VE (red) and EE (black) of Fe/N-CC-1000 over 300 cycles at the reported current density of 140 mA $cm^{-2}$. Additional measurements and model results are in the Supporting Information.

## 3 Limitations

The original 70 questions and a separate 30-question adversarial set informed development; the 20 held-out questions cover flawed premises only. Factual and multi-hop pass rates approached ceiling, and only four held-out questions distinguished the retrieval settings. One automated judge scored all benchmark responses and belongs to the same model family used to help draft the held-out questions; human ratings covered first-round full-system responses only, used reference key points and included no baseline responses. Graph retrieval, screening, evidence assembly, prompts and generation budgets differ across the implementations, so the comparison cannot identify individual component effects. Extraction accuracy and the correctness of evidence-screening decisions were not measured. Curated graph-only rules and evidence-restoring fallback provide incomplete protection against incompatible context. Numerical rules use lexical context and regular-expression matching rather than explicit binding of a value to its physical role; a mixed processing/operating-temperature statement can therefore be misparsed. The electrode study is one case; it does not quantify changes in research cost or route selection. Its comparison confounds precursor addition with treatment temperature, so the precursor contribution is not isolated. The origin of ordered carbon within the composite is unresolved, and declining efficiency over 300 cycles does not establish deployment lifetime. The MD model has a non-reactive Fe–C interaction, a much shorter heating schedule, a maximum below the 1000–1100 °C treatments, and no independent structural classification of the proposed iron phases. It therefore cannot establish the experimental mechanism or explain the 1000 °C performance maximum.

# 4 Conclusion

FlowBD-R1 achieved a rubric-based pass rate of 93.3% across the combined 90-question benchmark, compared with 86.1% for text-only hybrid RAG and 84.4% for the LLM alone. The paired comparison on the 20 held-out adversarial questions remained inconclusive, and the current experiments do not isolate component contributions. Experts rated the full system's first-round answers higher for completeness than for scientific accuracy or practical utility. In the electrode case, the researcher-selected Fe/N-containing precursor route gave its highest measured energy efficiency at 1000 °C among the three temperatures, while efficiency declined over the separate 300-cycle record. By retaining source links and the evidence removed or restored before generation, FlowBD-R1 enables inspection of a response against its battery context. Component-controlled comparisons and additional experimental cases are needed to establish which retrieval operations improve answer quality and whether the retrieved evidence changes research decisions.

# 5 Methods

## 5.1 Model and implementation configuration

All three settings used Kimi K2.6 through SiliconFlow (Pro/moonshotai/Kimi-K2.6), with answer-generation temperature 0.0 and thinking disabled in the configuration. The full system also ran a parallel auxiliary LLM analysis at temperature 0.2 with thinking enabled and no explicit output cap configured. Its text was displayed only in the interface and was not supplied to answer generation; its duration was included in end-to-end timing. Configured output ceilings were 50,000 tokens for both retrieval pipelines and 8,000 for LLM-only, and the retrieval pipelines used a repetition penalty of 1.1. Prompts and agent limits differed between settings. Recorded response lengths were well below the configured ceilings.

Retrieval used BAAI BGE-M3 embeddings with 1,024 dense dimensions and BAAI/bge-reranker-base reranking. OCPP used deterministic rules without an LLM call; query parsing and Cypher generation were separate operations. For rubric-based pass/fail scoring, Claude

Opus (claude-opus-4-7) used at most 2,048 output tokens, thinking disabled and the endpoint-default temperature. The separate reference-free panel comprised claude-opus-4-7, deepseek-ai/DeepSeek-V4-Pro, zai-org/GLM-5.2 and Qwen/Qwen3.8-27B. In that panel, Claude used at most 1,500 output tokens with adaptive medium-effort reasoning; the other judges used temperature 0.0 and at most 1,500 visible-response tokens, with reasoning at platform defaults. Responses were generated on 29–30 November 2026, pass/fail judgments on 30 November, and reference-free ratings on 1 December. The answer generator was excluded from both judging roles.

## 5.2 Literature data acquisition and preprocessing

The literature search covered Web of Science, Scopus, USPTO, EPO, CNIPA, ChemRxiv and arXiv for records published between 2000 and 2025. The core Boolean query was:

(redox flow battery OR RFB)<br>
AND (vanadium OR iron-chromium OR organic OR zinc)<br>
AND (electrolyte OR electrode OR efficiency).

Battery-system and component terms supplemented the core query. Document type, source identifiers and bibliographic metadata supported deduplication and source tracing. Screening retained RFB-specific compositions, preparation or processing conditions, measurements, mechanisms and performance data. Records without sufficient technical content, usable full text or identifiable sources were removed. Reviews were included when they offered structured comparisons, mechanisms or system-level information. The text index contains 510 distinct document identifiers, each corresponding to a source parsing unit. Different parsing units can refer to the same publication; this count describes indexing units. Each identifier matched one graph document (509 exact matches and one normalized match). The graph also contained two documents outside the text index: a liquid-flow fuel-cell article, from which one graph fact entered the generation prompt in 9 of the 180 full-system runs, and an internal technical report that contributed no facts and was never retrieved. The 512 graph document nodes corresponded to 501 distinct content hashes, and the 510 indexed units to 499, so some parsing units duplicate the same content. Patent records did not pass the full-text technical-content screening; the index therefore contains journal articles and preprints.

MinerU converted full text to structured Markdown using layout analysis, reading-order reconstruction, table recognition and optical character recognition. Related segments were merged across pages, and multi-column text was reordered. Tables and equations retained source links. Parent chunks contained up to 1,500 characters with 100-character overlap; child chunks contained up to 500 characters with 100-character overlap. Retrieval searched child chunks and supplied the corresponding parent context to generation. Each chunk retained its document identifier, filename, battery-system label and parent–child link. The 16,894 parent chunks and 66,728 child chunks were embedded and stored in Milvus, giving 83,622 records in total. Parsed documents then underwent schema-guided extraction for graph import (Section 5.3).

## 5.3 Ontology-guided knowledge graph construction

The ontology is a domain schema for battery systems, active materials, electrolytes, membranes, electrodes, operating conditions, properties and performance [3, 5, 25]. In the evaluated graph, entity types and fact predicates preserve these semantic distinctions. A fact links to a supporting chunk, which in turn links to its source document. Graph chunks were segmented by layout element during graph construction and are distinct from the fixed-window Milvus chunks.

The graph contained 210,299 content nodes and one generation marker. These totals were measured directly from the evaluated database. No separate measurement quantified extraction accuracy or its effect on answer correctness.

## 5.4 Multi-agent query processing, hybrid retrieval and context assembly

The online pipeline coordinates query-parsing, retrieval and generation agents [11, 18, 19]. Query parsing extracts entities, technical intent, battery-system context and search terms. Graph retrieval translates Chinese terms into English and uses exact matching for short terms. It retains query-relevant facts with supporting documents, keeping measurements together with their material, metric, value and available conditions. In parallel, BGE-M3 encodes dense and sparse text queries [48]. Reciprocal rank fusion (RRF) combines their search rankings [49]; retrieved child chunks are mapped to parent passages, which the cross-encoder reranks. Table 2 lists the configured limits. The document-level system filter applies to text retrieval in both retrieval settings and is separate from graph-only OCPP.

**Table 2.** Retrieval configuration used in the evaluated pipelines.

| Stage | Configuration |
| --- | --- |
| Graph query | Up to five entities and five keywords; at most 40 facts per question and six per subject. |
| Dense text index | Hierarchical navigable small world (HNSW); M=24, efConstruction =400, inner-product metric and search ef =800. |
| Text candidates and RRF | 180 child chunks from each of dense and sparse search; RRF constant k=60. |
| Parent reranking | Up to 180 parent passages scored by BAAI/bge-reranker-base; top 30 retained. |
| Text system filter | Matching document-level battery-system label when triggered; applied in 86/180 runs in each retrieval setting. |

OCPP screens graph evidence with curated domain and battery-system vocabularies, allowing neutral relations to pass. It then applies six prototype numerical ranges: vanadium concentration 1.0–3.5 mol $L^{-1}$, efficiency (0,100]%, iron–chromium electrolyte pH below 1, aqueous voltage below 1.8 V, operating temperature below 80 °C, and current density 20–300 $mA\ cm^{-2}$. These ranges are screening assumptions with restricted scope. Rules skip values that cannot be parsed. If fewer than ten relations remain, fallback restores the preceding or original set. OCPP was applied in 166/180 final runs, with fallback in 2/166 applications. The module operates on retrieved graph evidence and does not formally verify a complete multi-hop reasoning path. After screening, fixed context-assembly rules remove duplicate or weakly relevant content, preserve metadata and combine graph background with reranked text passages; no separate trainable fusion step is used. The full system can add a battery-system affiliation hint or a comparison with a graph value and instructs the generator to flag premises that conflict with the evidence. Affiliation hints appeared in ten final runs and numerical comparisons in two. Queries, retrieved content, filtering decisions, timing and citations were logged.

## 5.5 Retrieval provenance and reference traceability

The provenance record stores query interpretation and retrieval operations [27–29]: parsed entities, intent, battery context and search terms; Neo4j results and executed Cypher statements; and Milvus passages with relevance information. OCPP adds relation counts, applied rules, removed and retained evidence, and fallback restoration. Reranked text passages receive reference numbers linked to documents. The generator is instructed to use graph background without assigning it numbered literature citations, while source links remain in the retrieval log. These records describe context assembly rather than a complete internal reasoning process. The interface can generate a concept map from a completed answer, but none of the 180 evaluated FlowBD-R1 runs produced one.

## 5.6 System evaluation protocol

Domain experts curated the original 70 questions, which informed development along with a separate set of 30 adversarial questions for premise checking. The 20 held-out questions followed the development set's trap-type proportions; candidates testing the same point as an original or development question were replaced. The model-assisted drafts were revised and frozen before any system answered them; none rewrote a development question. Each setting received the question text. Claude Opus (claude-opus-4-7) assigned a task-rubric-based pass/fail verdict to each of the 540 responses, with setting and round omitted from judge inputs. The membrane-selection rubric for A-22 was corrected in July 2026, before the final runs, because its scoring points did not match the question; all settings used the corrected rubric. One worked example in the retrieval-pipeline prompts was adapted from original question B-01 during development and was absent from the LLM-only prompt. We averaged rounds within each question and estimated paired differences with 5,000 question-level paired bootstrap samples and two-sided within-question sign permutation. Under the frozen rerun rules, seven full-system attempts on the original set were replaced: six after database failures and one after empty entity extraction prevented a graph call. Completed graph searches returning zero entities remained eligible (19/180 retained full-system responses). No baseline run required replacement.

For the reference-free assessment, each of the four judges received the question and the anonymized first-round FlowBD-R1 answer, without a reference answer, system identifier or round label. Each judge rated scientific accuracy, completeness and practical utility from 1 to 5. No baseline answers were included. Figure 3d reports the arithmetic mean for each judge and dimension across the same 90 answers.

### 5.6.1 Expert rating protocol

Three domain-expert reviewers, none of whom participated in system development, each assessed all 90 retained first-round FlowBD-R1 responses using a common questionnaire on 4 December 2026. The questionnaire contained the question, reference key points and system response. Reviewers assigned integer scores from 1 to 5 for scientific accuracy, completeness and practical utility, and classified premise recognition as recognized, partially recognized or unrecognized for the 30 adversarial questions. All 810 dimension scores were complete. Scores were averaged across reviewers within each response; means and sample standard deviations were then calculated across the 90 response-level means. Inter-rater agreement was estimated using a two-way random-effects, absolute-agreement, average-measure ICC for three raters, ICC(A,3). Premise-recognition outcomes were summarized by majority vote within each question. Baseline answers were not human-rated. Unlike the reference-free model judges, the expert reviewers had access to reference key points.

## 5.7 Expert-guided preparation and sample identities

3-Aminophenol, $FeCl_3 \cdot 6H_2O$ and HMT were mixed at molar ratios of 1:0.7:0.6, 1:1:0.7 and 1:2:1, respectively. The corresponding amounts of the three reagents were (2, 1.4, 1.2), (2, 2, 1.4) and (2, 4, 2) mmol, respectively. The reagents were stirred in 60 mL of distilled water at 30 °C for 2 h and heated in a 100 mL PTFE-lined autoclave at 160 °C for 4 h. The autoclave was allowed to cool naturally to room temperature. PAN cloth (20 mm × 50 mm) was pre-carbonized at 800 °C for 2 h under $N_2$. After the precursor was applied, the cloth was left at room temperature for 12 h to allow impregnation and then dried at 80 °C for 4 h. For the selected 1:1:0.7 route, the loaded cloth was heated at 1 °C $min^{-1}$ under $N_2$ to 900, 1000 or 1100 °C and held for 4 h. After cooling naturally to room temperature, the samples were immersed in 100 mL of 4 mol $L^{-1}$ HCl for 8 h, rinsed with deionized water and dried. The samples are Fe/N-CC-900, -1000 and -1100. For comparison, the precursor-free cloth pre-carbonized at 800 °C and the commercial reference cloth were denoted as P-CC and T-CC, respectively.

### 5.8 Materials characterization and reporting

The local morphology, pore structure, surface chemistry, and overall structural order of the electrodes were characterized by TEM/HRTEM, nitrogen adsorption–desorption isotherms, N 1s and Fe 2p XPS, C K-edge XANES, GIWAXS, and Raman spectroscopy.

### 5.9 Exploratory molecular-dynamics model

The reported MD model used LAMMPS (29 August 2024), AIREBO for C–C [43], Fe_mm.eam.fs for Fe–Fe [44], and a 12–6 Lennard–Jones Fe–C interaction with a 10-Å cutoff. The periodic cell was approximately $76 \times 40 \times 40$ $Å^3$ and contained 5,000 C and 2,500 Fe atoms, with a 0.5-fs step. The schedule was 0.5 ns at 300 K, a 4.5-ns ramp to 1200 K (0.2 K $ps^{-1}$), and a 0.5-ns hold. N, O and the precursor network were not represented. RDFs, coordination numbers and displacements describe this heating trajectory: the first Fe–C peak is non-monotonic, and C–C peak heights and coordination do not show uniform monotonic ordering. MSD has units of length squared; a temperature trace during heating is neither an equilibrium diffusion-coefficient curve nor a phase diagram. The non-reactive Fe–C interaction cannot establish carbide chemistry, and coordination changes alone do not identify iron phases.

### 5.10 Electrochemical and full-cell measurement records

Electrochemical and single-cell measurements included Fe-couple peak-current scaling, fitted impedance components, voltage–capacity profiles, rate tests and 60- and 300-cycle tests. The effective electrode area was 10 $cm^2$. Each reservoir contained 80 mL of mixed electrolyte (1.2 mol $L^{-1}$ $FeCl_2$, 1.4 mol $L^{-1}$ $CrCl_3$ and 2.5 mol $L^{-1}$ HCl), circulated at 20 mL $min^{-1}$. Single-cell tests were conducted within a voltage window of 0.7–1.2 V at 140 mA $cm^{-2}$ for the temperature comparison and long cycling, and across a rate sequence from 80 to 200 mA $cm^{-2}$ and back to 80 mA $cm^{-2}$. Charge and discharge capacities are positive branch integrals of $|I(t)|$, with consistent time units. For positive terminal voltage, the corresponding energies are $\int |I(t)|V(t)\,dt$. CE, VE, and EE were evaluated on the same cycle using the definitions in the Results section, with endpoint efficiency retention distinguished from capacity retention.

## Funding

This work was supported by the Shanghai Municipal Special Program for Basic Research on General AI Foundation Models (Grant No. 2025SHZDZX025D02), the Young Elite Scientists Sponsorship Program of the Beijing High Innovation Plan (Grant No. 20250867), the Beijing Natural Science Foundation (Grant No. 2262028), the National Natural Science Foundation of China (Grant No. 22308376), and the Frontier Interdisciplinary Exploration Research Program of China University of Petroleum, Beijing (Grant No. 2462025XKQY002).

*Supporting Information*

# FlowBD-R1

**Xiangru Wang[†], Xuan Zhou[†], Runfa Zhao, Chunming Xu, Tianhang Zhou[*]**

China University of Petroleum (Beijing), Beijing 102249, China

[†] Xiangru Wang and Xuan Zhou contributed equally to this work.

[*] Corresponding author. Email: zhouth@cup.edu.cn (Tianhang Zhou).

# Figures S1–S8 provide additional measurements and simulations for the iron–chromium flow-battery electrode case.

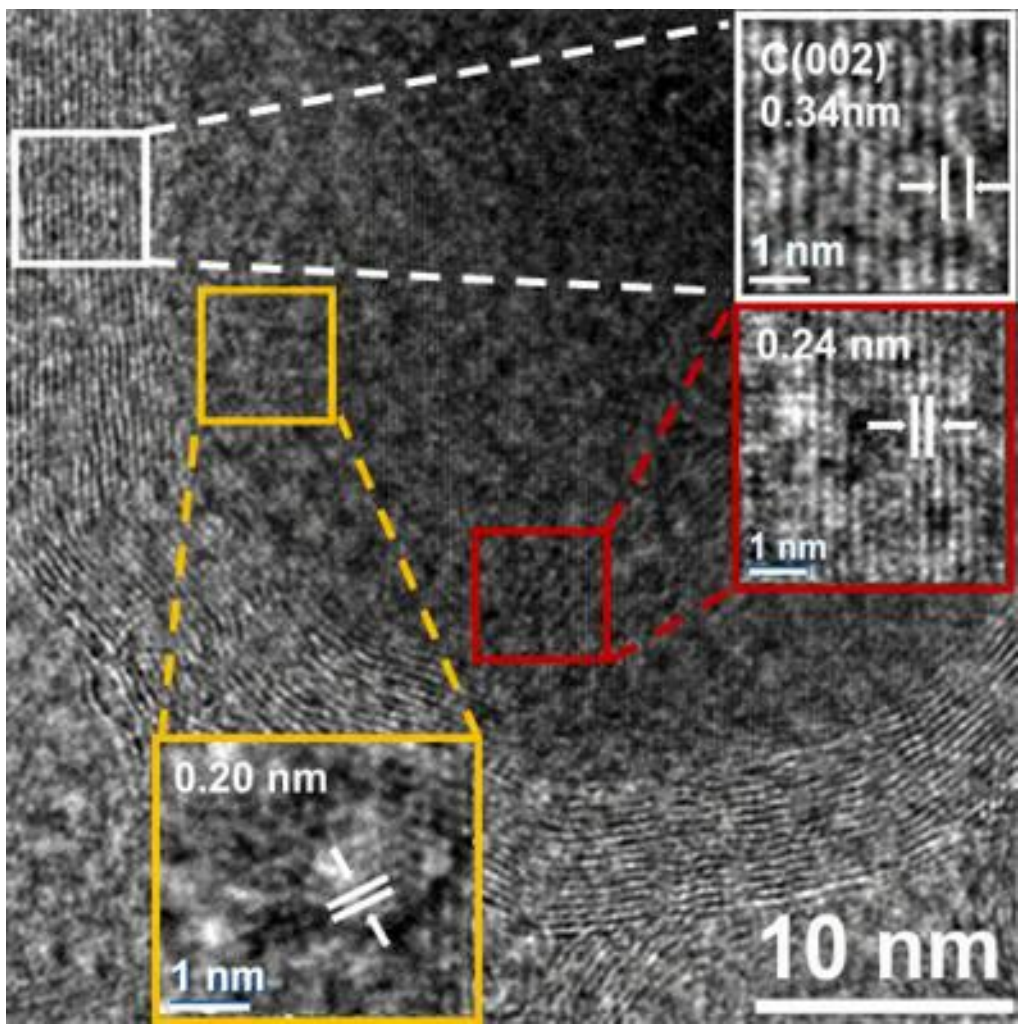

Figure S1. HRTEM before acid washing, with local spacings near 0.34, 0.20 and 0.24 nm. The 0.34 nm spacing is consistent with graphitic C(002) ordering, whereas the 0.24 nm feature remains unassigned and the 0.20 nm spacing alone cannot distinguish metallic Fe from nearby iron-carbide reflections.

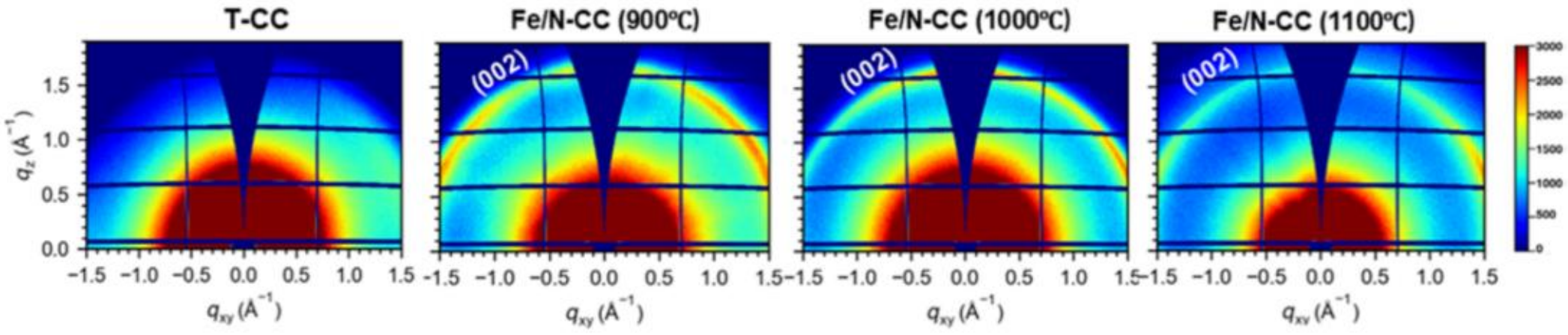

Figure S2. Two-dimensional GIWAXS patterns of the reference and treated cloths.

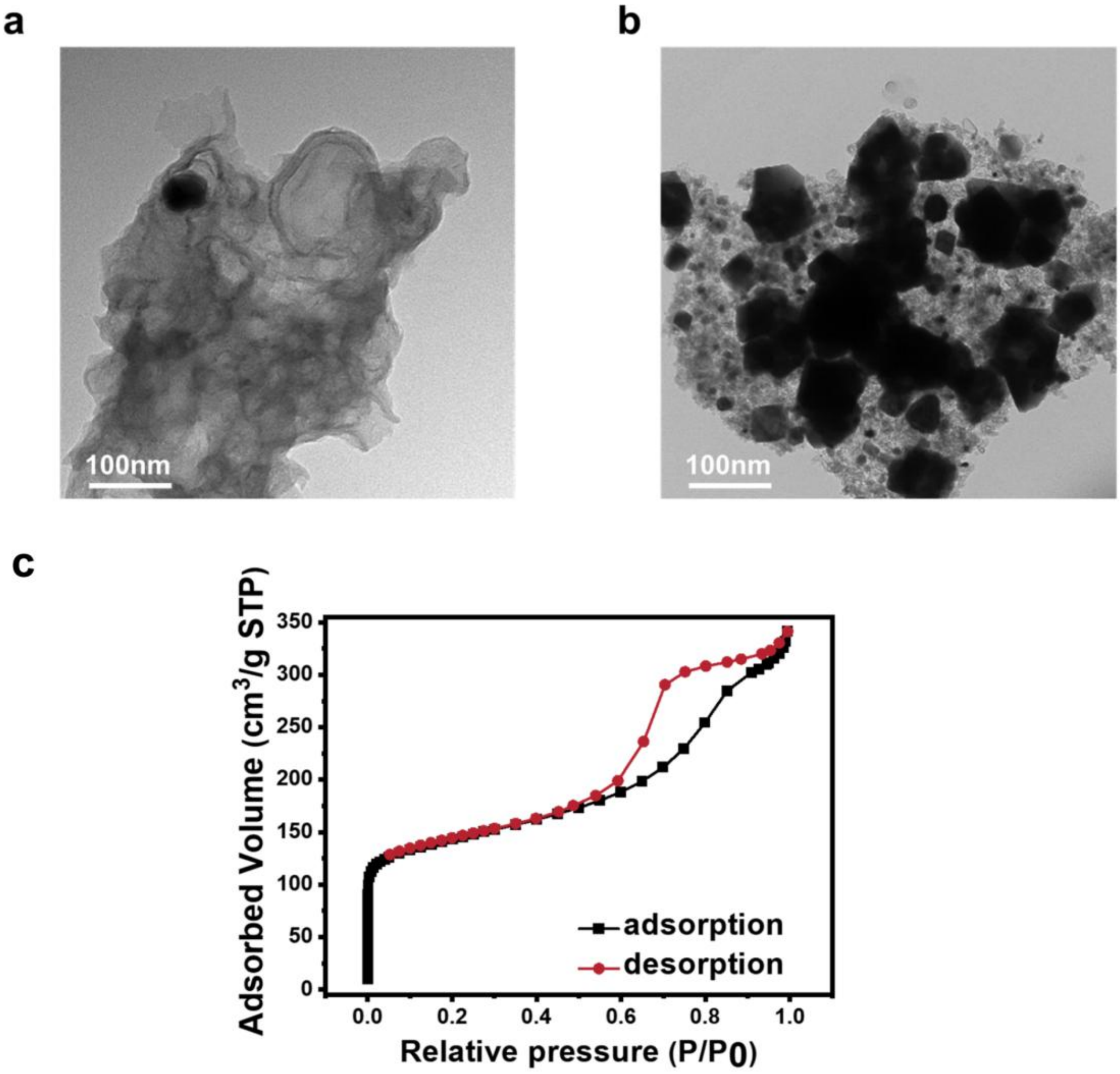

Figure S3. TEM images of the pyrolysed precursors prepared at molar ratios of (a) 1:0.7:0.6 and (b) 1:2:1. c, Nitrogen adsorption–desorption isotherm of the 1:1:0.7 electrode.

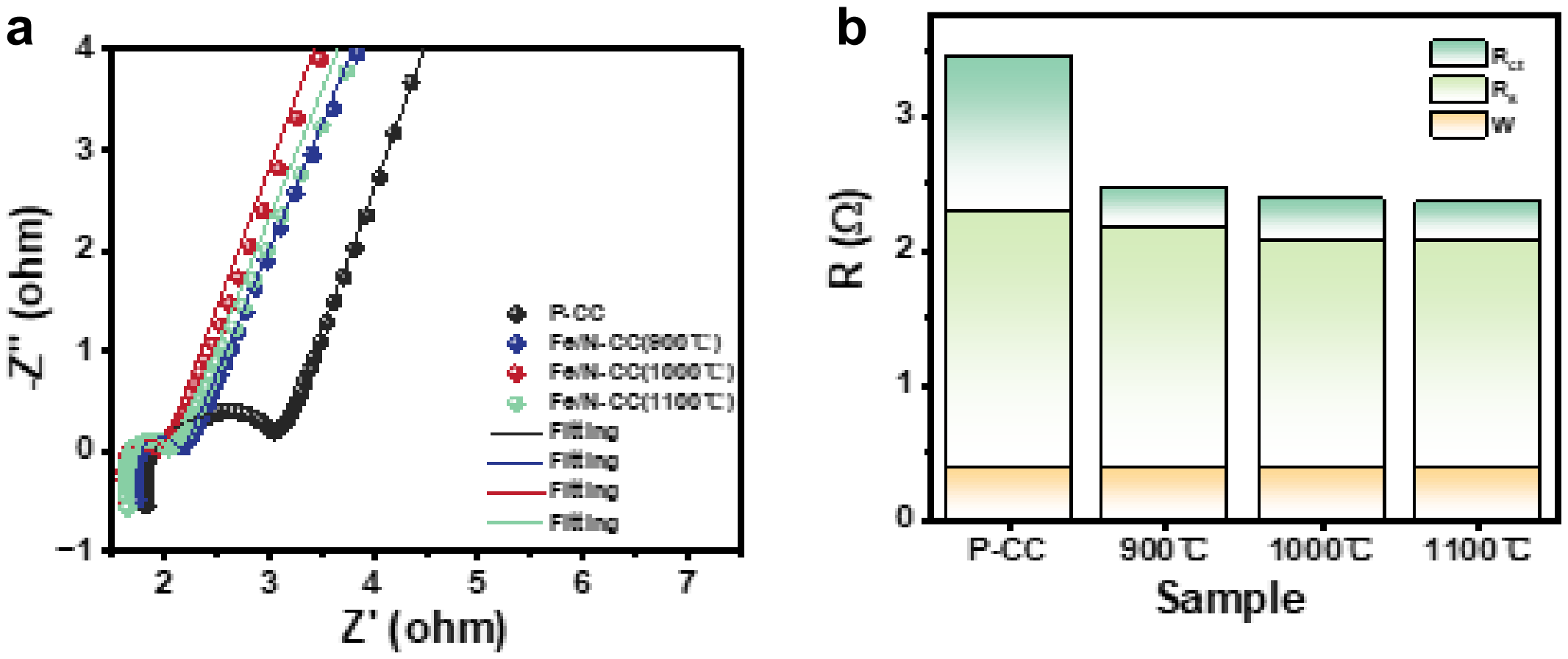

Figure S4. a, Reported impedance data and fit curves for P-CC and Fe/N-CC prepared at 900, 1000 and 1100 °C. b, Reported fit parameters labelled $R_s$, $R_{ct}$ and W, corresponding to ohmic resistance, charge-transfer resistance and a Warburg contribution, respectively.

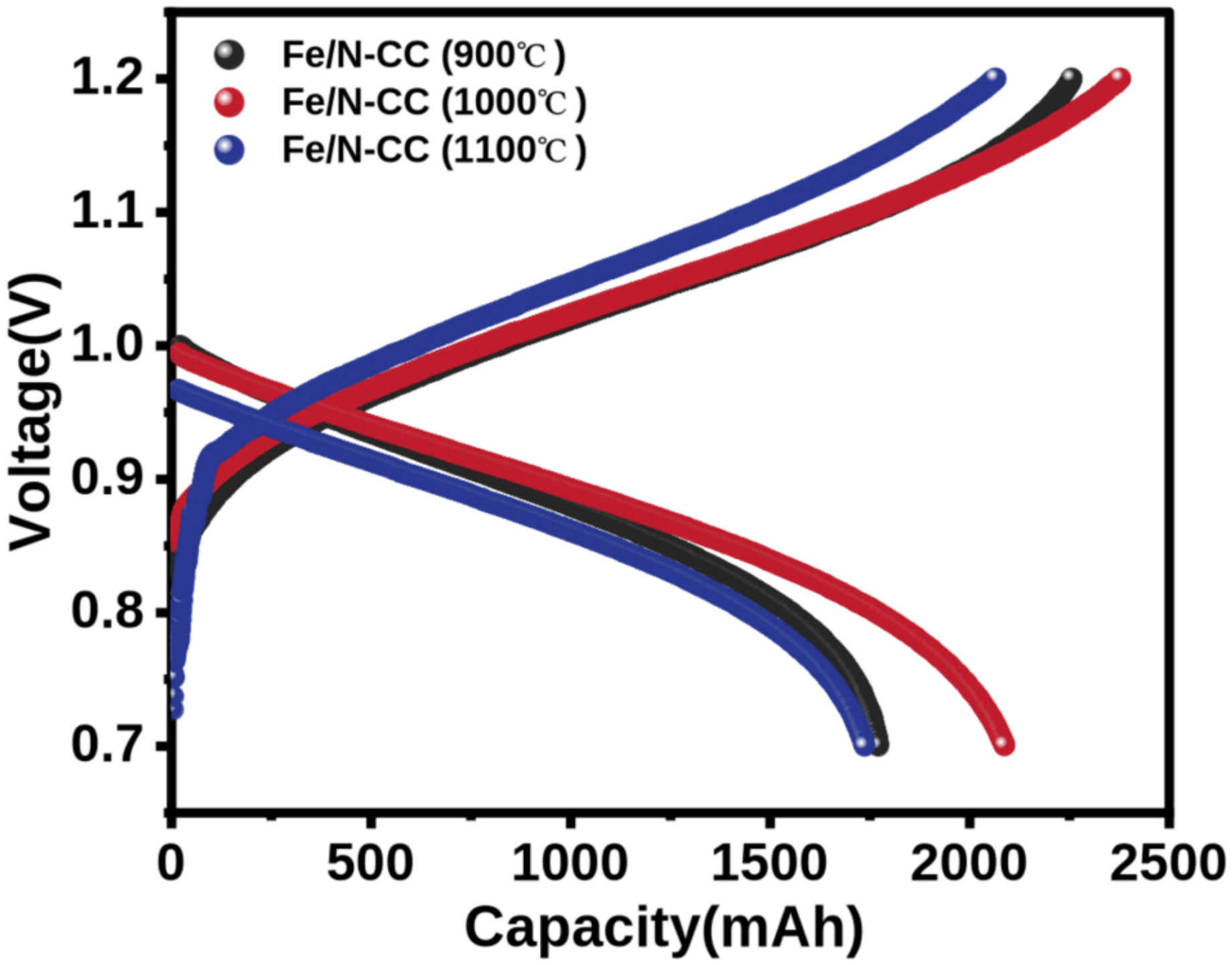

Figure S5. Representative voltage–capacity profiles for the three treatment temperatures at the reported current density of 140 mA $cm^{-2}$.

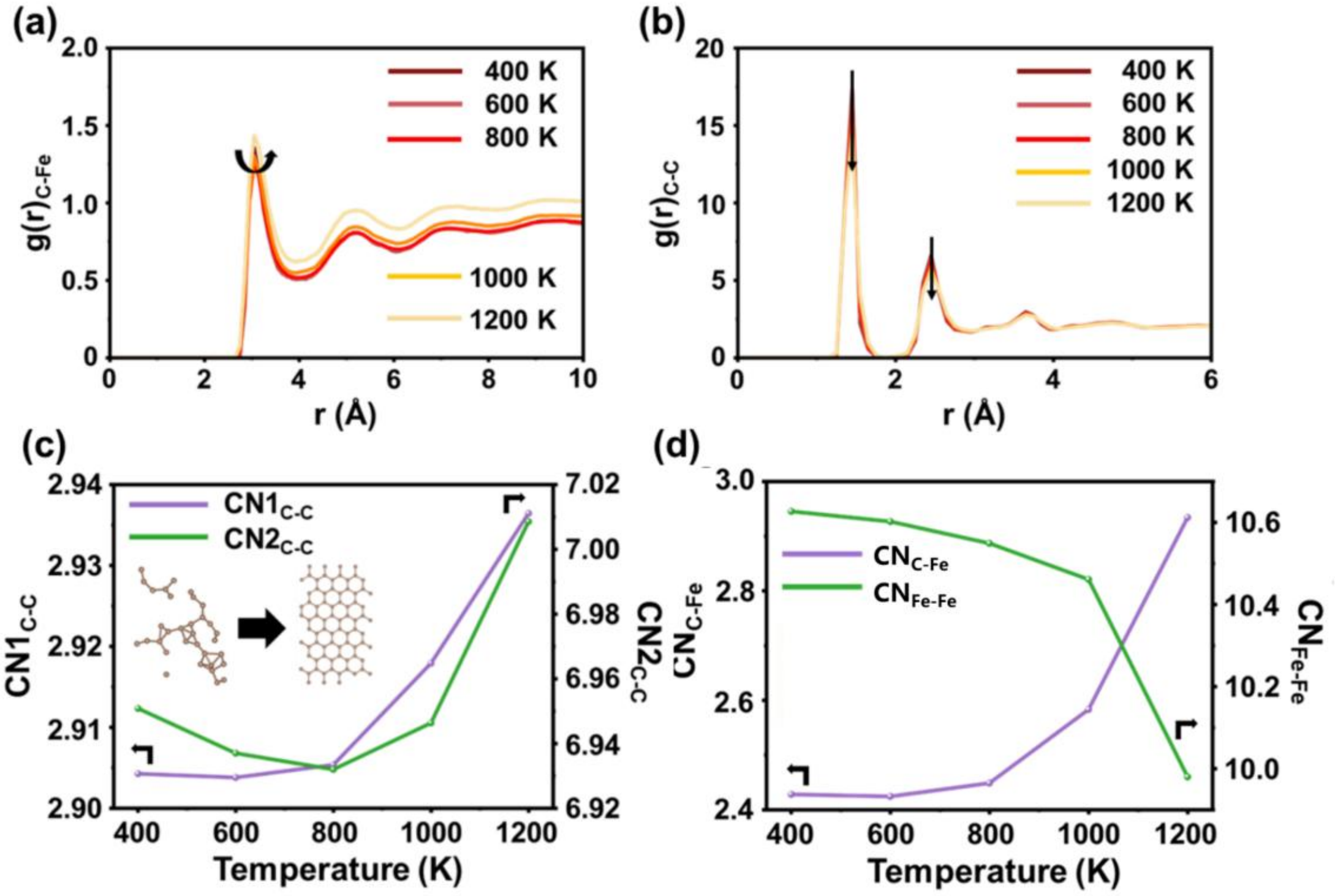

Figure S6. Radial distribution functions and coordination numbers along the heating ramp. The carbon structures in (c) are schematic. In (d), the purple and green curves show the C–Fe and Fe–Fe coordination numbers, respectively. The curves alone do not identify the iron phases.

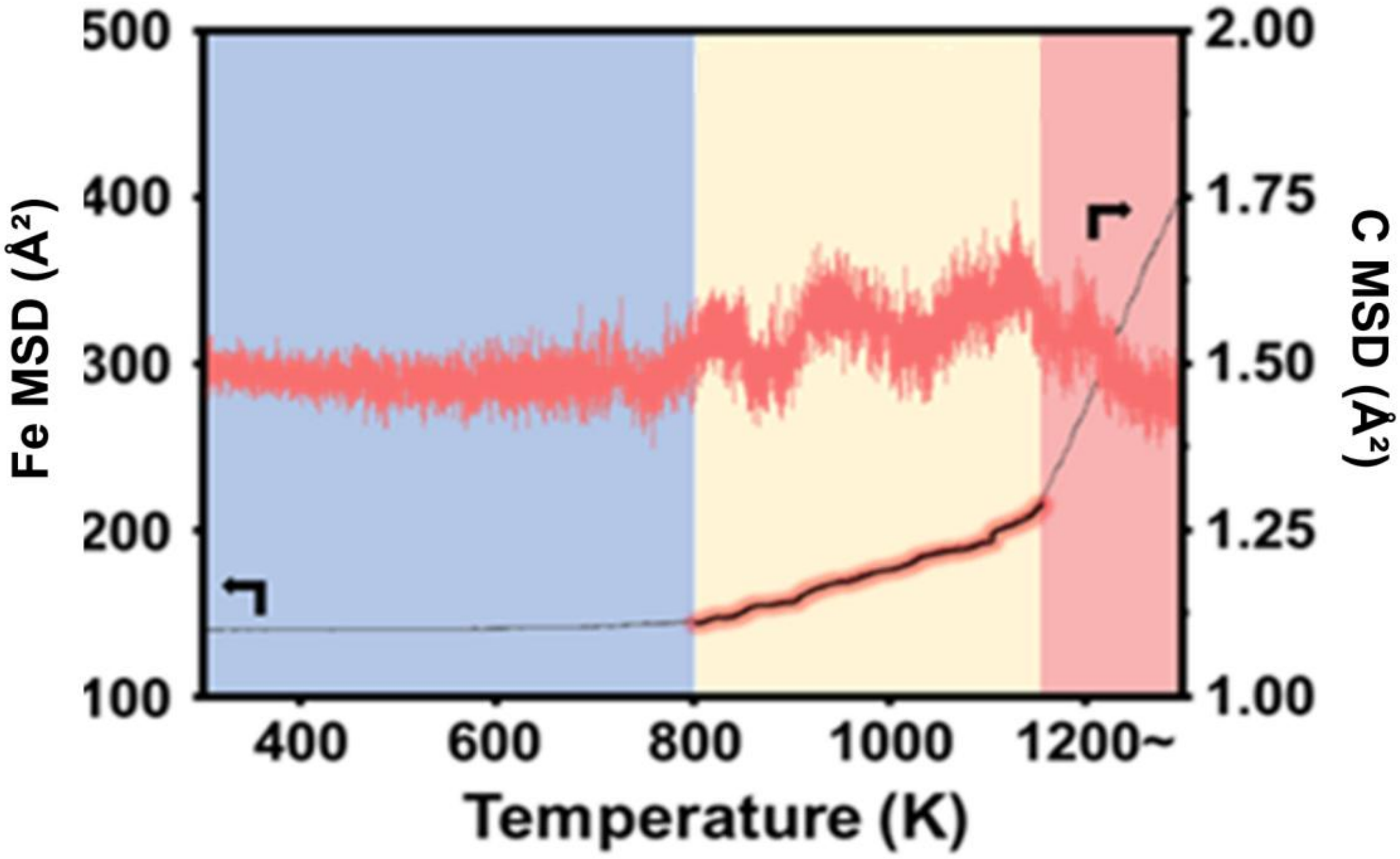

Figure S7. Mean squared displacements of Fe and C along the heating ramp. The shaded bands are visual guides and do not denote phase boundaries.

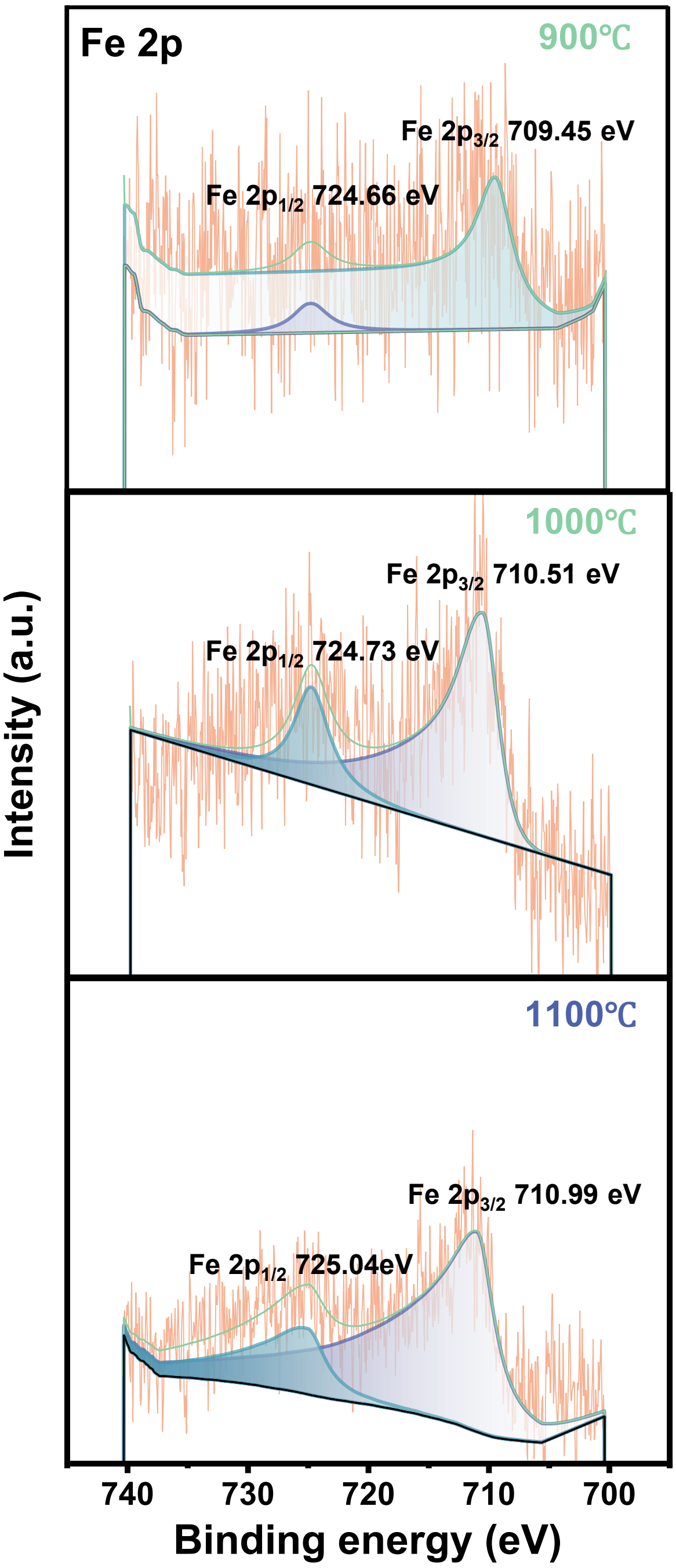

Figure S8. Fe 2p XPS spectra of the pyrolysed 1:1:0.7 precursor labelled by treatment temperature (900, 1000 and 1100 °C). Peak positions alone do not determine an Fe–$N_x$ coordination geometry.